\documentclass[a4paper, 10 pt, conference]{ieeeconf}  
\usepackage[a4paper, left=.75in, right=.75in]{geometry}
\usepackage{graphicx}
\usepackage{subfigure}
\usepackage{balance}
\usepackage{comment}
\usepackage{mathtools}
\DeclarePairedDelimiter{\ceil}{\lceil}{\rceil}
\usepackage{stfloats}
\IEEEoverridecommandlockouts                              

\title{\LARGE \bf
Generate while Sensing - Intelligent Imaging with Memristive Pixel-CNN 
}

\author{A. Bakambekova $^{1}$, O. Krestinskaya $^{1}$ and A.P. James$^{2}$
\thanks{$^{1}$King Abdullah University of Science and Technology, Saudi Arabia}%
\thanks{$^{2}$IIITM-K/Digital University Kerala
        {\tt\small apj@ieee.org}}%
}

\begin{document}

\maketitle
\thispagestyle{empty}
\pagestyle{empty}

\begin{abstract}

Gated Pixel Convolution Neural Network (PixelCNN) is a computationally intensive network that is useful for generating visual data. The prediction and generating pixels is a challenging but useful task for many fields such as forensics, machine vision and robotics. However, implementing PixelCNN in edge devices is a challenging task due to learning complexity and computational limits. In this paper, we present the design of neuro-memristive circuits for computing PixelCNN cells in analog domain as a co-processor unit in edge devices. The architecture was designed using 180nm CMOS technology and carbon-chalcogenide memristive devices.
On-chip area of the proposed architecture unit is $24.756mm^2$, while power depends on the size of the input image and the configuration of the overall network. The power required to generate the images sequentially is $154.336mW$.

\end{abstract}


\section{Introduction}


There have been several progress in the area of analog neural network in the recent times \cite{zhang2020neuro}. The approach in the field have been to speed up the dot-product computations, and effectively make use of resistance change memories in crossbar architectures. Recently proposed General Adversarial Networks (GAN) \cite{krestinskaya2020memristive,berthelot2017began,reed2016generative} and Auto-regressive generative models \cite{gregor2013deep,uria2016neural}, such as Pixel Recurrent Neural Network (Pixel RNN) \cite{oord2016pixel}, Long Short Temp Memory (LSTM) \cite{theis2015generative}, Pixel Convolutional Neural Network (PixelCNN) \cite{van2016conditional} and PixelCNN++ \cite{salimans2017pixelcnn++}, have shown promising results in the generation of visual data, while also being computationally intensive. Training such architectures can be slow, and often require large dataset for robustness leading to high computational cost. 


In this paper, we propose an analog neuro-memristive hardware implementation of Gated PixelCNN  architecture.  The broader aim of developing this system is to integrate it as a miniaturized hardware accelerator for edge AI computing. The main advantages of the proposed analog architecture is the ability to process the images directly from the pixel sensor in edge devices making it suitable for real-time computing reducing data latency and data capture errors that comes with use of data converters and storage.


\section{Background}

\begin{figure}[h!]
    \centering        
    \includegraphics[width=80mm]{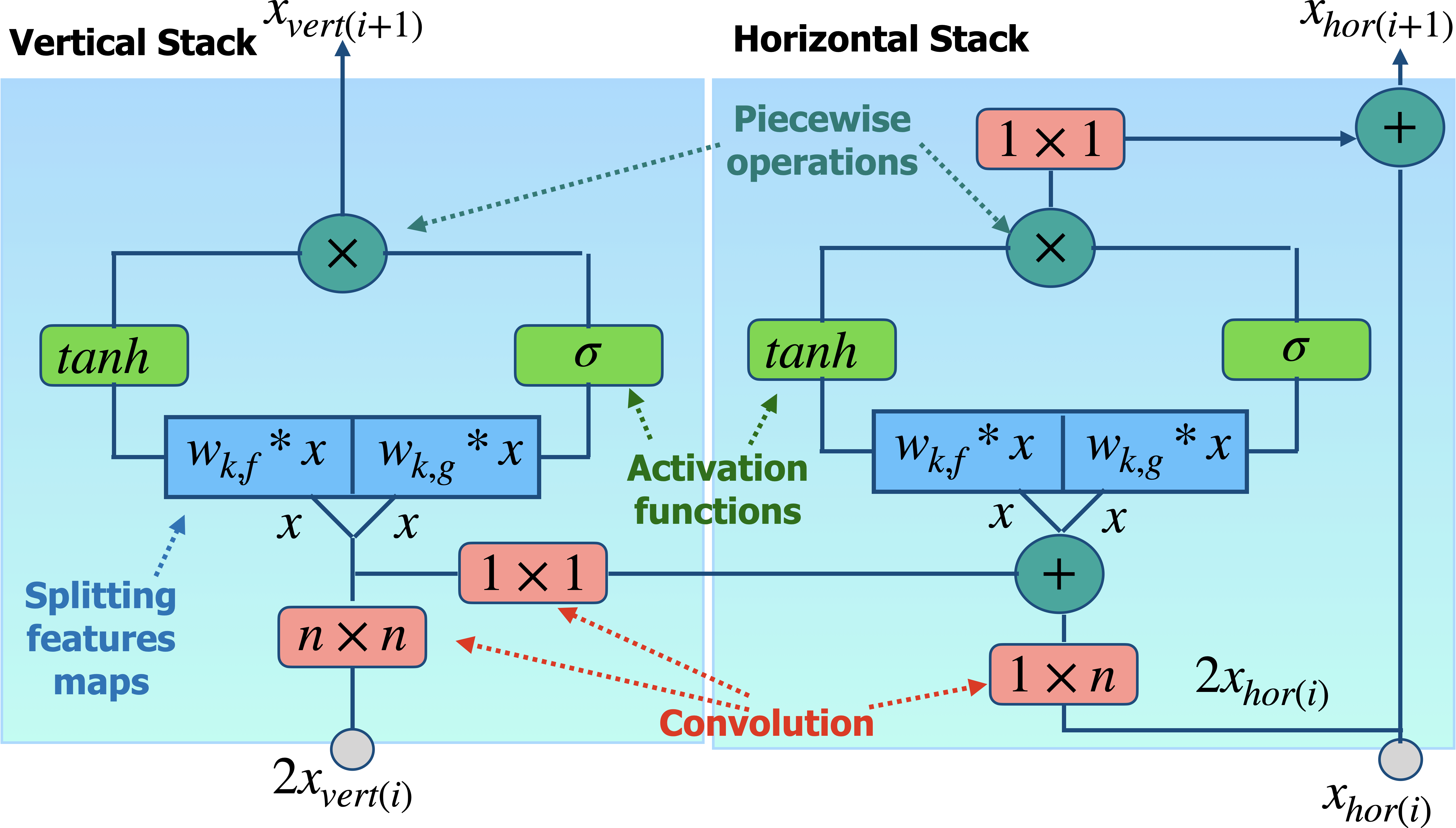}
    \caption{Gated PixelCNN architecture \cite{van2016conditional}.}
    \label{fig:f1}
\end{figure}

Gated PixelCNN \cite{van2016conditional,salimans2017pixelcnn++} performs the generation of an image by sequential modelling of the pixels.
Eq. \ref{e1} refers to the distribution of pixels in image $\mathbf{x}$ in PixelCNN architecture, where $x_i$ corresponds to a single pixel \cite{van2016conditional}. Any pixel in an image depends on its neighbourhood - i.e. above pixels and pixels on the left. This conditional distribution is modeled by CNN, which allow the parallel prediction of all the conditional distributions during the training. Whereas, the prediction stage after the training is performed sequentially one pixel at a time.

\begin{equation}
\label{e1}
    p(\mathbf{x})=\prod\limits_{i=1}^{n^2}p(x_i|x_1,...,x_{i-1})
\end{equation}

In comparison to the PixelRNN, the Gated PixelCNN cell allows to reduce the training time  \cite{van2016conditional}.
Gated PixelCNN is a combination of CNN with LSTM gates \cite{hochreiter1997long}. In Gated PixelCNN, the Rectifier Linear Unit (ReLU) activation function between conventional convolutional layers of PixelCNN is replaced by the gated activation function in Eq. \ref{e2}, where $\sigma$ is a sigmoid activation function and $k$ is a convolution layer number.

\begin{equation}
\label{e2}
   \mathbf{y}=\mathrm{tanh}(W_{k,f}*\mathbf{x})\odot \sigma(W_{k,g}*\mathbf{x})
\end{equation}

\begin{figure*}[hb!]
    \centering       
    \includegraphics[width=170mm]{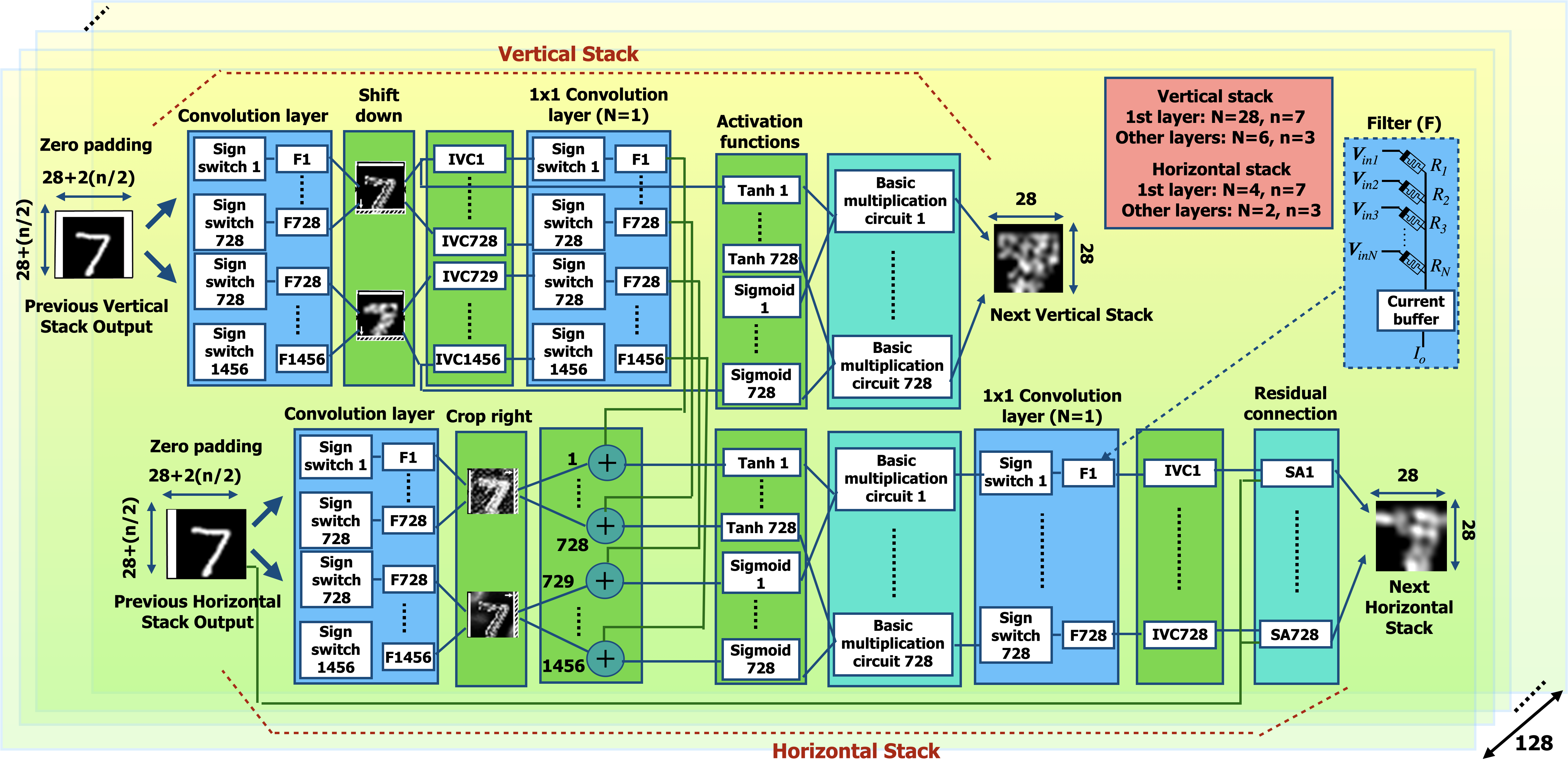}
    \caption{Analog memristive architecture of PixelCNN.}
    \label{fig:f2}
\end{figure*}

The Gated PixelCNN cell is illustrated in Fig. \ref{fig:f1}. This cell represents a single gated activation block, which has two parallel flows of data. These flows are called vertical and horizontal stacks and are responsible for analyzing different parts of the input picture. All the pixels placed above the $x_i$ are processed in the vertical stack, and the pixels to the left from $x_i$ as well as the data from the vertical stack (($1 \times 1$) convolution output) are analyzed in the horizontal stack. 

The overall PixelCNN architecture consists of 13 layers with 128 filters in each layer. Independent of the layer number, both vertical and horizontal stacks first perform the convolution operation on the outputs of the previous vertical and horizontal stacks, respectively. Input data is convoluted with ($n\times n$) masked filter in the vertical stack, which is equivalent to ($\ceil*{n/2}\times n$) convolution accompanied by appropriate padding and cropping, and with ($n\times 1$) masked filter in the horizontal stack, which can be implemented as ($\ceil*{n/2}\times 1$) convolutions with right cropping and left padding. 

Each input to the stack is convoluted twice: with $W_{k,f}$ for the hyperbolic tangent activation function, and with $W_{k,g}$ for the sigmoid activation function. Outputs of these two functions are multiplied piece wise in each stack and the result of the multiplication in the vertical stack becomes the input to the next gated activation block. The output in the horizontal stack is convoluted with ($1\times 1$) filter and summed with the original horizontal stack input to the block.

\section{Analog Memristive PixelCNN design}

\begin{figure}[hb!]
    \centering        
    \includegraphics[width=80mm]{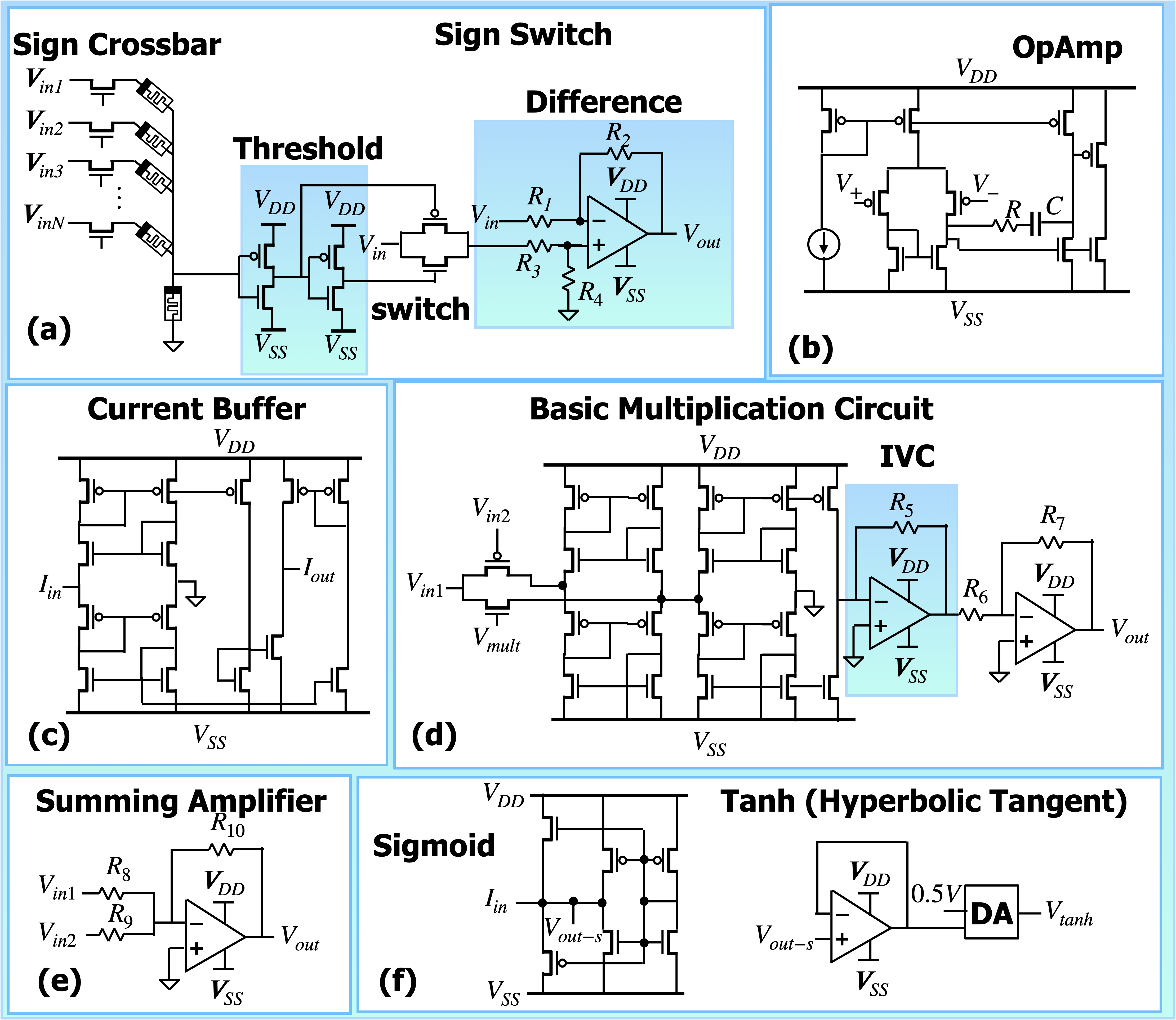}
    \caption{Building blocks and analog circuit components of the proposed PixelCNN: (a) sign control circuit for memristive filters, (b) Operational Amplifier (OpAmp), (c) summing amplifier, (d) current buffer, (e) multiplication circuit, (f) sigmoid and hyperbolic tangent.}
    \label{fig:f3}
\end{figure}


Fig. \ref{fig:f3} illustrates the circuit components used in PixelCNN design. Fig. \ref{fig:f3} (a) shows the implementation of negative memristive weights in the convolutional filters. The resistive levels of the memristors cannot be negative.
Therefore, if the weight in the filter is trained to be negative, the input signal to this weight is replaced by its negative equivalent. The sign of the weight is stored in the sign crossbar, which using voltage divider principle controls the threshold circuit consisting of two analog inverters. The voltage across the load memristor is supplied to the inverter. If the memristor in the sign crossbar is in $R_{on}$ state and the voltage across the load memristor is high, then the first inverter is driven to $V_{SS}$ and switches the PMOS transistor to ON state in sign switch circuit. In turn, NMOS transistor is controlled by the output of the second inverter  in the threshold block $V_{DD}$ opposite to the output of the first inverter, which switches ON the NMOS transistor. Therefore, this configuration switches ON the sign switch circuit and the difference from crossbar outputs the voltage with opposite sign $V_{out}=-V_{input\_pixel}$. If the memristor in the sign crossbar is set to $R_{off}$, the voltage across the load memristor is low, which drives the first inverter to $V_{DD}$ turning OFF the PMOS transistor in sign switch circuit. Therefore, the switch is OFF, and the output of differential amplifier $V_{out}=V_{input\_pixel}$.

Fig. \ref{fig:f3} (b) illustrates the design of operational amplifier (OpAmp), which is a conventional two state OpAmp. 
Fig.  \ref{fig:f3} (c)  demonstrates the current buffer that is used in the convolutional filters to read the output current. It isolates the filter crossbar column and creates a virtual ground.  Fig. \ref{fig:f3} (d) illustrates the multiplication circuit that is used to compute element by element multiplication of outputs from sigmoid and hyperbolic tangent in the calculation of horizontal and vertical stack output. The multiplication is based on the subtraction of the transistor currents, which is propositional to $V_{in1}\times V_{in2}$, when the $V_{mult}=0V$ \cite{ krestinskaya2018learning}. Fig. \ref{fig:f3} (e) illustrates the design of the summing amplifier.  Fig. \ref{fig:f3} (f) illustrates the implementation of sigmoid  and hyperbolic tangent activation functions used in PixelCNN design.

\section{Results and discussion}

The circuit has been simulated in SPICE using 180nm CMOS technology and carbon-chalcogenide memristive devices \cite{campbell2015carbon}. These memristive devices have large variability making the design with these devices challenging. The study on this device ensure that broad range of other more stable devices could be used to build the proposed circuit in far more robust way.

\begin{figure}[ht!]
    \centering     
    \subfigure[]{
    \includegraphics[width=25mm]{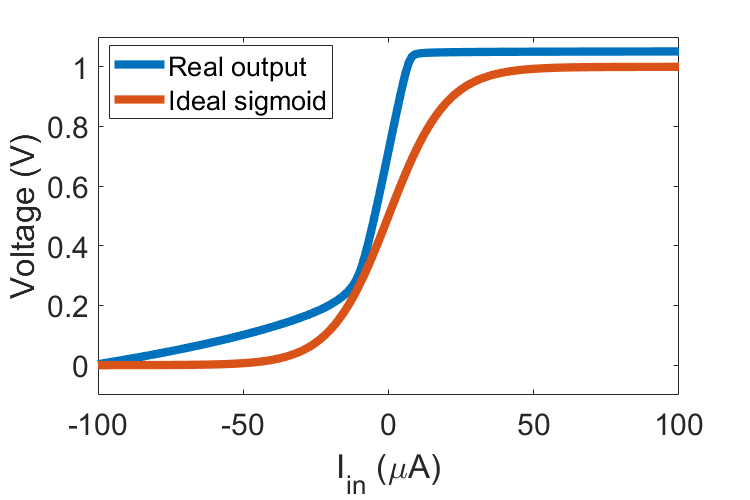}}
    \subfigure[]{
    \includegraphics[width=25mm]{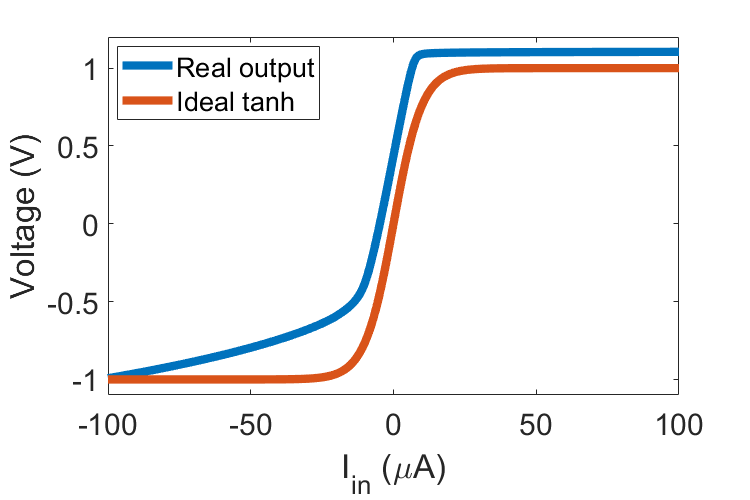}} \subfigure[]{
    \includegraphics[width=25mm]{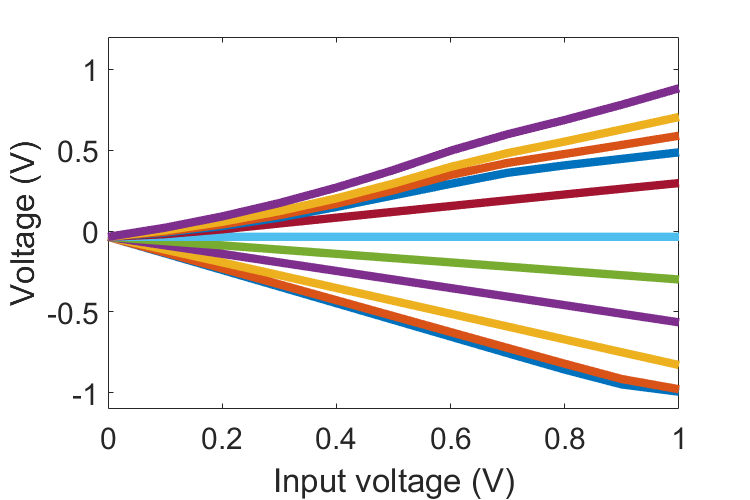}}
    \caption{Simulation of circuit components: (a) sigmoid function, (b) hyperbolic tangent function, (c) analog multiplier.}
    \label{fig:resCir}
\end{figure}

Fig. \ref{fig:resCir}  illustrates the simulation results of analog circuit components of the proposed neuro-memristive gated PixelCNN design. The sigmoid (Fig. \ref{fig:resCir} (a)) and hyperbolic tangent ((Fig. \ref{fig:resCir} (b)) waveforms obtained from the circuit simulation are compared to the ideal sigmoid. Fig. \ref{fig:resCir} (c) illustrates the analog multiplier performance.

\begin{figure*}[hb!]
    \centering     
    \subfigure[]{
    \includegraphics[width=30mm]{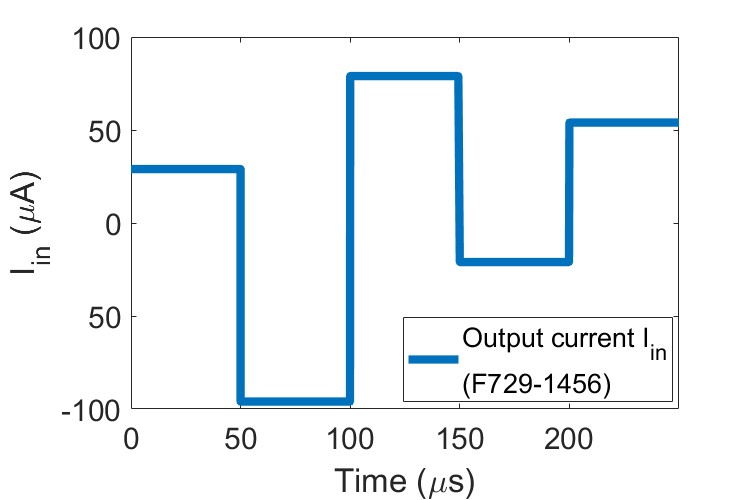}}
    \subfigure[]{
    \includegraphics[width=30mm]{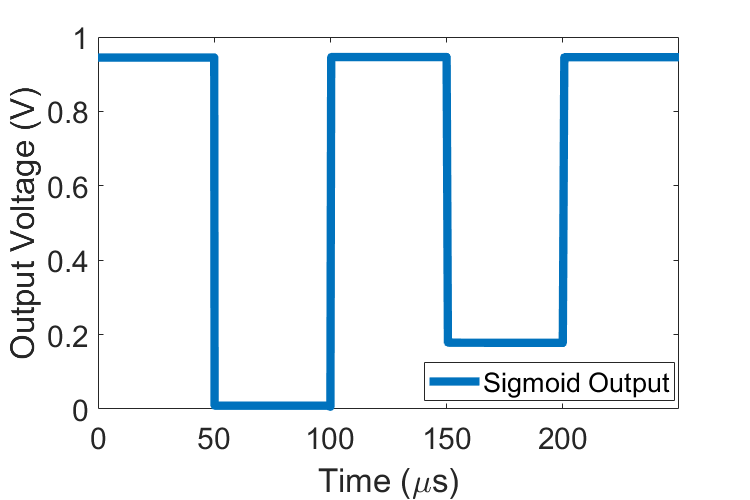}}
    \subfigure[]{
    \includegraphics[width=30mm]{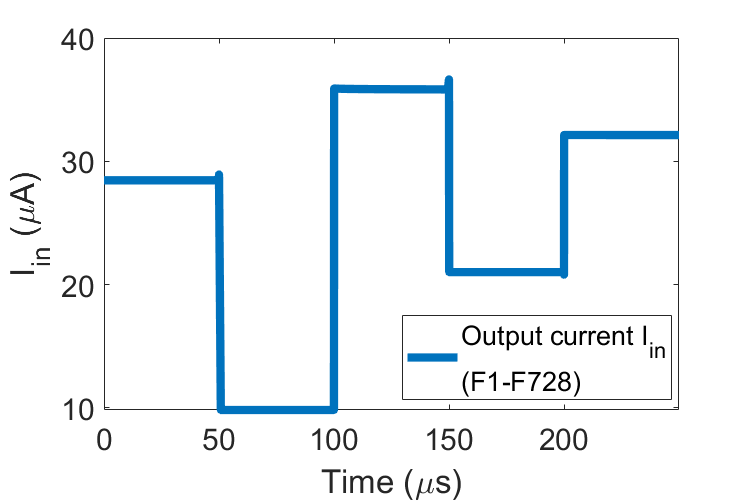}}
    \subfigure[]{
    \includegraphics[width=30mm]{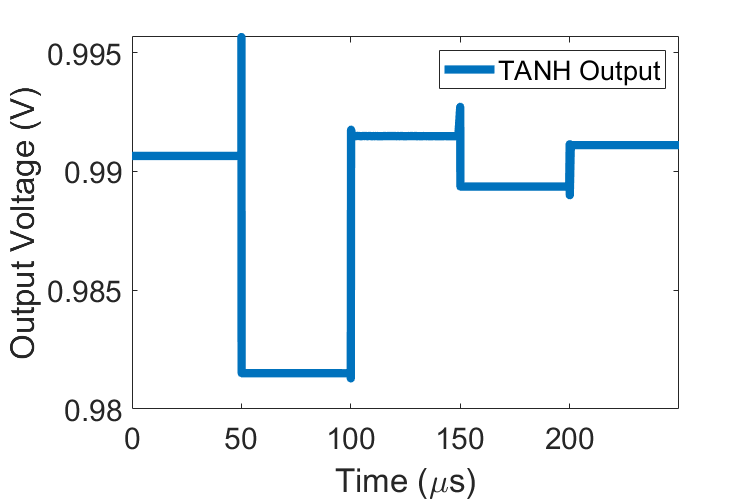}}
    \subfigure[]{
    \includegraphics[width=30mm]{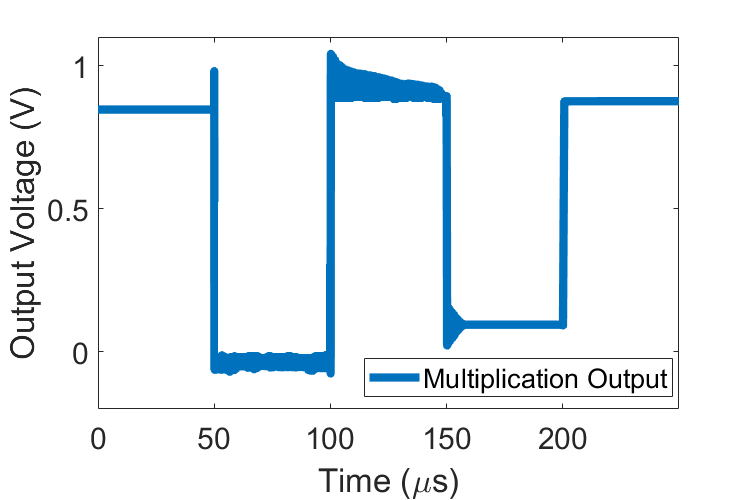}}
    \caption{Transient Analysis of main circuit components: (a) crossbar output current (input to the sigmoid), (b) output of the  sigmoid function, (c) input to hyperbolic tangent function, (d) hyperbolic tangent output, (e) analog multiplier.}
    \label{fig:tran}
\end{figure*}

The transient analysis for the proposed architecture is illustrated in Fig. \ref{fig:tran}. Fig. \ref{fig:tran} (a) shows the output current from the crossbar convolutional filter connected to the sigmoid activation function. Fig. \ref{fig:tran} (b) illustrates corresponding sigmoid output. Fig. \ref{fig:tran} (c) shows the output current from the convolutional memristive filter connected to the hyperbolic tangent activation function, and Fig. \ref{fig:tran} (d) shows the corresponding output of hyperbolic tangent. Fig. \ref{fig:tran} (e) represents the multiplication output of sigmoid and tangent output voltages. 

\begin{figure*}[hb!]
    \centering     
    \subfigure[]{
    \includegraphics[width=15mm]{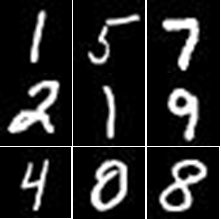}}
    \subfigure[]{
    \includegraphics[width=15mm]{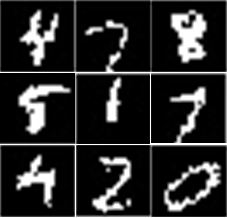}}
    \subfigure[]{
    \includegraphics[width=15mm]{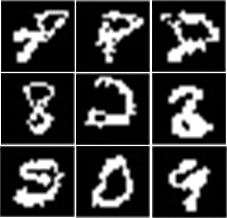}}
\subfigure[]{
    \includegraphics[width=15mm]{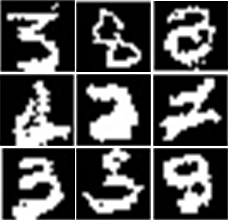}}
\subfigure[]{
    \includegraphics[width=15mm]{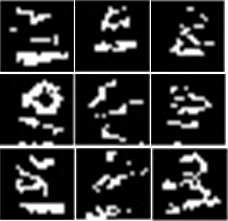}}
\subfigure[]{
    \includegraphics[width=15mm]{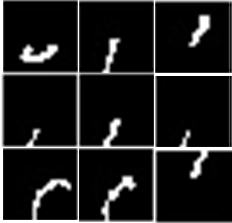}}
        \subfigure[]{
    \includegraphics[width=15mm]{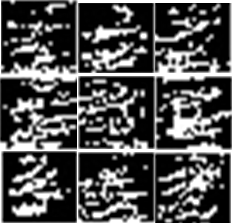}}
    \caption{System level simulation for MNIST handwritten digits database depending on the memristor variability: (a) ideal output, (b) without memristor variability, and memristor variabilities of (c) 10\%, (d) 20\%, (e) 30\%, (f) 40\% and (g) 50\%.}
    \label{fig:syst}
\end{figure*}

Table \ref{t1} contains the on-chip area and power dissipation of separate circuit components used in the design. The overall on-chip area required for the memristive analog unit is $24.755715mm^2$.  The number of memristors in the crossbar has a negligible contribution to the overall on-chip area.
The training of the proposed system is power consuming, especially if performed in parallel which can be reduced by sequential processing. The generation of the image after training, is performed sequentially; therefore, the power consumption is small, however, the image generation speed can be slow due to the sequential processing.

\begin{table}[h!]
\label{t1}
\centering
\caption{On-chip area and power dissipation of system components}
\scalebox{.9}{
\begin{tabular}{|l|c|c|}
\hline
\textbf{Circuit components} & \multicolumn{1}{l|}{\textbf{On-chip area}} & \multicolumn{1}{l|}{\textbf{Maximum power dissipation}} \\ \hline
Basic Multiplication              & $720.26\mu m^2$                               & $456.88\mu W$                                           \\ \hline
OpAmp                       & $1905.96 \mu m^2$                          & $48355.00 \mu W$                                                \\ \hline
Thresholding Circuit        & $0.78 \mu m^2$                            & $458.97\mu W$                                            \\ \hline
Switch Sign Control         & $14.40\mu m^2$                               & $973.98\mu W$                                                \\ \hline
Current Buffer             & $280.00\mu m^2$                                  & $560.35\mu W$                                                   \\ \hline
Sigmoid Circuit             & $2.54 \mu m^2$                           & $245.36\mu W$                                              \\ \hline
\end{tabular}
}
\end{table}

The system level simulation  results performed for MNIST database are shown in Fig. \ref{fig:syst}. Fig. \ref{fig:syst} (a) illustrates the ideal images.  Fig. \ref{fig:syst} (b) shows the digits obtained from system level simulation. Fig. \ref{fig:syst} (c), Fig. \ref{fig:syst} (d), Fig. \ref{fig:syst} (e), Fig. \ref{fig:syst} (f) and Fig. \ref{fig:syst} (g) illustrate the simulation results for the simulation of variability in memristive components of the proposed PixelCNN for resistive level variation of 10\%, 20\%, 30\%, 40\% and 50\%, respectively. For more than 20\% variation in resistive levels of memristive devices, the generated imaged are distorted and difficult to distinguish the generated numbers.

\section{Conclusion}

In this paper, we presented an analog neuro-memristive circuit design of Gated PixelCNN. Such analog hardware can find applications in near sensor computing and integration to edge devices, where the computing resources are limited by area and power constraints. The Gated PixelCNN does not get degraded even with $\pm$20\% changes in memristance values indicating the robustness of the network to tolerate large circuit parasitic and device variability.
On-chip area of a single cell suitable for parallel training and sequential testing/generating is $24.756mm^2$, and power consumption is $154.336mW$ for the generating process which can be reduced by using lower technology nodes. Given generative networks take days to train on high-end GPU systems, and are practically not possible to realise in edge devices. The proposed hardware accelerator can improve both training and inference times, and bring a step forward in the possibility to create generative networks for edge devices.

\bibliographystyle{IEEEtran}
\bibliography{ref}
\balance
\end{document}